%% file: main.tex
\documentclass{biometrika}
\makeatletter
\def\ps@plain{\firstpage{\thepage}\let\@mkboth\@gobbletwo\def\@oddhead{}\let\@evenhead\@oddhead\def\@oddfoot{}\let\@evenfoot\@oddfoot}
\makeatother

\usepackage{amsmath}
\usepackage{newtxtext}
\usepackage[subscriptcorrection]{newtxmath}
\usepackage{bm}
\usepackage{mathtools}
\usepackage{dsfont}
\usepackage{multirow}
\usepackage[colorlinks=true,citecolor=blue,linkcolor=blue,urlcolor=blue]{hyperref}

\input{macros}

\allowdisplaybreaks

\begin{document}

\jname{Biometrika}
\jyear{2026}
\jvol{}
\jnum{}
\cyear{2026}

\input{frontmatter}

\maketitle

\begin{abstract}
This paper studies domain adaptation under label shift when target responses are unobserved. To estimate target parameters defined by estimating equations, we propose a sieve density ratio weighting estimator that recovers the marginal response density ratio by matching covariate moments over linear sieves without parametric or working-model assumptions. We establish the consistency and asymptotic normality of the proposed estimators for both continuous and discrete responses, and prove semiparametric efficiency in the continuous case. We further construct a closed-form consistent estimator of the asymptotic variance or covariance matrix that avoids solving integral equations and directly yields confidence intervals and Wald tests. Simulations and an application to visceral adipose tissue data from the National Health and Nutrition Examination Survey illustrate the finite-sample performance of the method.
\end{abstract}

\begin{keywords}
Covariate balancing; Density ratio; Domain adaptation; Label shift; Semiparametric efficiency; Sieve estimation.
\end{keywords}

\section{Introduction}
Domain adaptation \citep{kouw2019review} aims to transfer knowledge across heterogeneous populations. Unlike supervised transfer learning \citep{zhuang2020comprehensive} and multi-task learning \citep{zhang2021survey}, unsupervised domain adaptation operates without target responses, which are often costly and time-consuming to collect, as well as restricted by privacy constraints.

A motivating application arises in cardiometabolic epidemiology. Anthropometric covariates such as waist circumference and body mass index (BMI) are routinely recorded, whereas imaging-derived measures of visceral adipose tissue (VAT) are often unavailable in new cohorts \citep{neeland2019visceral, ross2020waist}. Because excess visceral fat marks elevated cardiometabolic risk, estimating upper VAT quantiles in an unlabelled target cohort is of clinical interest. Demographic shifts can alter the marginal VAT distribution across cohorts while the conditional distribution of waist circumference and BMI given VAT remains stable. Motivated by this structure, we consider a labelled source sample $\mathcal{D}_{P}$ and an unlabelled target sample $\mathcal{D}_{Q}$ under label shift, where the conditional covariate distributions satisfy $p(\bx\mid y)=q(\bx\mid y)$ while the marginal response distributions $p(y)$ and $q(y)$ may differ.

Label shift has been widely studied in classification \citep{saerens2002adjusting,storkey2008training,pmlr-v80-lipton18a,DBLP:conf/iclr/Azizzadenesheli19,NEURIPS2020_219e0524}. Continuous responses without target labels are more challenging because they require estimating an unknown density ratio function $\rho(y)=q(y)/p(y)$ rather than finitely many class proportions. Existing methods face notable limitations. \citet{zhang2013domain} estimated $\rho(y)$ via kernel mean matching, which requires $O(n^3)$ operations and lacks principled tuning without target labels. \citet{nguyen2016continuous} proposed an $L_2$-distance importance-weight estimator (L2IWE), which relies on a parametric conditional model in supervised settings and lacks asymptotic distribution theory for downstream parameter estimation. 

Recently, \citet{lee2025doubly} developed doubly flexible (DF) and singly flexible (SF) estimators for general estimating equations. Both methods require a working density ratio, which can cause substantial bias or variance inflation under misspecification, and focus on point estimation, leaving statistical inference unaddressed. To overcome these limitations, \citet{lee2026efficient} proposed a multi-stage procedure. They estimate $\rho(y)$ via kernel smoothing from an initial guess to attain semiparametric efficiency and construct confidence intervals. However, the procedure requires solving ill-posed first-kind Fredholm integral equations across a response grid alongside multi-bandwidth kernel smoothing and conditional expectation estimation. These considerations motivate an estimator that avoids integral equations and kernel smoothing altogether.

Label shift is also related to nonignorable missing data. Under response-biased sampling, \citet{chen2020pseudo} estimated a missingness mechanism analogous to $\rho(y)$ by maximizing a pseudo-likelihood. However, nonignorable missing data methods operate within a single population with observed missingness indicators and typically impose parametric conditional models, such as exponential families, for identifiability. To connect two distinct populations without working models, we instead draw on covariate balancing from causal inference \citep{imai2014covariate, chan2016globally}.

In this paper, we propose a nonparametric sieve density ratio weighting (SDRW) method for target parameters defined by estimating equations. Under label shift, the target estimating equation equals a $\rho(Y)$-weighted source estimating equation. Rather than solving an ill-posed integral equation, we estimate $\rho(y)$ over a linear sieve by matching weighted source moments of covariate basis functions to their target counterparts, which reduces to a well-posed linear least-squares problem. Plugging the estimated weights into the source estimating equation yields the SDRW estimator. Furthermore, the same sieve projection approximates the unknown nuisance function in the efficient influence function in closed form, yielding a direct plug-in estimator of the asymptotic variance or covariance matrix for statistical inference.

Our contribution can be seen as threefold. We formulate density ratio estimation under label shift as a $K$-dimensional linear least-squares problem without parametric or working-model assumptions, yielding a computationally simple and numerically stable estimator. Furthermore, we establish the consistency and asymptotic normality of the SDRW estimator for both continuous and discrete responses, and show that it attains the semiparametric efficiency bound for continuous responses through single-step linear sieve weighting. Finally, we provide a consistent closed-form estimator of the asymptotic variance or covariance matrix that directly yields confidence intervals (or regions) and Wald tests, requiring neither integral equations nor kernel bandwidth selection.

The rest of the paper is organized as follows. Section~\ref{setup} introduces the problem setup and density ratio identification. Sections~\ref{continuous} and~\ref{discrete} develop the SDRW estimators, establish their consistency and asymptotic normality, and study asymptotic variance or covariance matrix estimation for continuous and discrete responses, respectively. Section~\ref{simulation} reports simulation studies, Section~\ref{realdata} analyses the NHANES dataset, and Section~\ref{discussion} concludes the paper with brief remarks.

We close this section with notation used throughout the paper. Vectors and matrices are in bold and scalars in regular type. For random vectors $\{\bX_{n}\}$ and positive scalars $\{a_{n}\}$, $\bX_{n}=O_{P}(a_n)$ and $\bX_{n}=o_{P}(a_n)$ mean that $\bX_{n}/a_n$ is bounded in probability and converges to zero in probability, respectively. For positive sequences, $a_n\lesssim b_n$ and $a_n=O(b_n)$ denote $a_n\leq Cb_n$ for some constant $C>0$, and $a_n\ll b_n$ denotes $a_n/b_n\rightarrow 0$. Convergence in distribution and in probability are written as $\overset{d}{\rightarrow}$ and $\xrightarrow{p}$. Let $\Vert\cdot\Vert_2$ be the Euclidean norm for vectors and spectral norm for matrices. For a matrix $\Mb$, write $\Mb^{\top}$ for its transpose and $\Mb^{\otimes 2} = \Mb\Mb^{\top}$. For a symmetric matrix $\Vb$, let $(\Vb)_{jj}$, $\lambda_{\min}(\Vb)$, and $\lambda_{\max}(\Vb)$ denote its $j$th diagonal entry, smallest eigenvalue, and largest eigenvalue, respectively. Write $\text{supp}(f)=\{\bx\in\mathcal{X}:f(\bx)\neq 0\}$, $[p]=\{1,\ldots,p\}$, and $\mathbb{I}(\mathcal{A})$ for the indicator of $\mathcal{A}$. For $s > 0$ and a domain $\mathcal{D}$, let $\bLambda^s(\mathcal{D})$ denote the H\"older smoothness class of order $s$ on $\mathcal{D}$. Expectations under $P$ and $Q$ are denoted by $E_{P}$ and $E_{Q}$, and $\mathcal{N}(\boldsymbol{0},\bSigma)$ denotes the zero-mean normal distribution with covariance matrix $\bSigma$.

\section{Background}\label{setup}
\subsection{Problem setup}
Suppose we observe a labelled source sample $\mathcal{D}_{P}=\{(\bX_i,Y_i)\}_{i=1}^{n}$ from population $P$ and an unlabelled target sample $\mathcal{D}_Q=\{(\bX_i,*)\}_{i=n+1}^{N}$ of size $N-n$ from population $Q$, where $\bX_i \in \mathbb{R}^{d_x}$ is a covariate vector, $Y_i \in \mathbb{R}$ is a scalar response, and $*$ indicates unobserved responses. Observations within each sample are independent and identically distributed, whereas observations across the two samples are independent but not identically distributed. Specifically, we assume the label shift condition $p(\bm{x} \mid y) = q(\bm{x} \mid y)$ while allowing $p(y)$ and $q(y)$ to differ, where $p$ and $q$ denote the densities (or probability mass functions) of population $P$ and $Q$, respectively. Let $\btheta^{*}\in\mathbb{R}^{d}$ be the target parameter (or parameter vector) uniquely solving $E_{Q}[\bG(\bX,Y,\btheta)]=\boldsymbol{0}$, where $\bG$ has dimension $d$. The method can be extended to over-identified estimating equations, which we do not discuss in this paper. This framework covers means, quantiles, regression coefficients, and smooth M-estimators, with examples given in Section~S1.2 of the Supplementary Material.

If $\{Y_i\}_{i=n+1}^{N}$ were observed, one could solve $(N-n)^{-1}\sum_{i=n+1}^{N}\bG(\bX_i,Y_i,\btheta)=\boldsymbol{0}$ to obtain the oracle estimator $\widehat{\btheta}_{N,\text{oracle}}$, which is infeasible here. Under label shift, let $\rho(y)=q(y)/p(y)$ denote the marginal response density ratio. A change of measure gives
\[
E_{Q}[\bG(\bX,Y,\btheta)] = E_{P}[\rho(Y)\bG(\bX,Y,\btheta)].
\]
Thus $E_{P}[\rho(Y)\bG(\bX,Y,\btheta^*)]=\boldsymbol{0}$, which motivates the weighted source estimating equation
\begin{align}\label{eq:ipw}
\frac{1}{n}\sum_{i=1}^{n}\rho(Y_i)\bG(\bX_i,Y_i,\btheta)=\boldsymbol{0}.
\end{align}
Because $\rho(y)$ is unknown in practice, we next establish its identification and nonparametric estimation using $\mathcal{D}_{P}$ and $\mathcal{D}_{Q}$.

\subsection{Identification}\label{identi}
The following lemma establishes the identification of $\rho(y)$.

\begin{lemma}\label{identi-of-rho}
Suppose the conditional distribution of $Y$ given $\bX$ under $P$ is complete, that is, for any measurable function $h$ with $E_{P}[\vert h(Y)\vert]<\infty$, $E_{P}[h(Y)\mid\bX=\bx]=0$ almost surely implies $h(Y)=0$ almost surely. If $a(y)$ satisfies
\begin{align}\label{balancing2}
E_{P}[a(Y)f(\bX)]-E_{Q}[f(\bX)]=0
\end{align}
for every integrable function $f$, then $a(y)=\rho(y)$ almost surely, where $\rho(y)=q(y)/p(y)$.
\end{lemma}

Lemma~\ref{identi-of-rho} identifies $\rho(y)$ through the moment condition \eqref{balancing2}. For continuous $Y$, \eqref{balancing2} constitutes an infinite-dimensional system, so we approximate it via linear sieves in Section~\ref{continuous}. For discrete $Y\in\{1,\ldots,J\}$, $\rho(y)$ reduces to a vector $\brho=(\rho(1),\ldots,\rho(J))^\top$, which can be determined by choosing no less than $J$ moment equations, and we denote the number of chosen equations by $J^*$. Section~\ref{discrete} treats the discrete case.

\section{Label shift domain adaptation with continuous \texorpdfstring{$Y$}{Y}}\label{continuous}
\subsection{Methodology}
To make \eqref{balancing2} tractable for continuous $Y$, we replace the arbitrary test function $f$ by the first $K$ functions of a smooth basis $\{v_k(\bx)\}_{k=1}^\infty$:
\begin{equation}\label{balancing3}
E_{P}[a(Y)v_k(\bX)]-E_{Q}[v_k(\bX)]=0,\qquad k=1,\ldots,K.
\end{equation}
Because $K$ moment conditions alone do not uniquely determine an unrestricted function $a(y)$, we apply the linear sieve method \citep{sieve1981,chen2007large} and approximate $a(y)$ by $\balpha_{K}^\top\bS_{K}(y)$, where $\bS_K(y)=(s_1(y),\ldots,s_{K}(y))^\top$ consists of the first $K$ functions from a basis $\{s_{j}(y)\}_{j=1}^{\infty}$ and $\balpha_{K}\in\mathbb{R}^{K}$. Equation \eqref{balancing3} is then approximated by the linear system
\[
E_{P}[\balpha_{K}^\top\bS_{K}(Y)v_k(\bX)]-E_{Q}[v_k(\bX)]\approx 0,\qquad k=1,\ldots,K.
\]
Write $\bV_{K}(\bx)=(v_1(\bx),\ldots,v_{K}(\bx))^\top$ and $\Ab_K=E_P[\bV_K(\bX)\bS_K(Y)^\top]$. When $\Ab_K$ is non-singular, the population sieve approximation $\rho^*(y)=\balpha_K^{*\top}\bS_K(y)$ solving $\Ab_K\balpha_K^*=E_Q[\bV_K(\bX)]$ is unique and approximates $\rho(y)$ uniformly.

\begin{lemma}\label{Identi}
Suppose that $\rho(\cdot)\in\bLambda^{s_1}(\mathcal{Y})$ has compact support with $s_1>2$, and $\Ab_{K}=E_{P}[\bV_{K}(\bX)\bS_{K}(Y)^\top]\in\mathbb{R}^{K\times K}$ is non-singular with $\lambda_{\min}(\Ab_{K}^\top\Ab_{K})\geq C_{\min}>0$ for all $K\geq 1$. Then
\[
\sup_{y\in\mathcal{Y}}\left\vert{\rho}^*(y)-\rho(y)\right\vert\lesssim K^{-s_1}\sup_{\bx\in\mathcal{X}}\Vert \bV_{K}(\bx)\Vert_2\sup_{y\in\mathcal{Y}}\Vert \bS_{K}(y)\Vert_2.
\]
\end{lemma}

\begin{remark}
For uniformly bounded bases such as B-splines, $\sup_{y\in\mathcal{Y}}\Vert \bS_{K}(y)\Vert_2$ and $\sup_{\bx\in\mathcal{X}}\Vert \bV_{K}(\bx)\Vert_2$ are $O(K^{1/2})$, whereas for orthonormal polynomials they are $O(K)$ \citep{newey1994asymptotic,newey1997convergence}.
\end{remark}

The sample counterpart of \eqref{balancing3} under the sieve approximation is
\begin{align}\label{empbalancing}
\frac{1}{n}\sum_{i=1}^{n}\balpha_K^\top\bS_K(Y_i)v_k(\bX_i)-\frac{1}{N-n}\sum_{i=n+1}^{N}v_{k}(\bX_i)=0,\qquad k=1,\ldots,K.
\end{align}
Because \eqref{empbalancing} need not admit an exact solution in finite samples, we estimate $\balpha_K^*$ by least squares:
\begin{equation}\label{simopt}
\begin{aligned}
\widehat{\balpha}_K&=\mathop{\arg\min}_{\balpha\in\mathbb{R}^{K}}\frac{1}{K}\sum_{k=1}^{K}\left\{\frac{1}{n}\sum_{i=1}^{n}\balpha^\top\bS_K(Y_i)v_k(\bX_i)-\frac{1}{N-n}\sum_{i=n+1}^{N}v_{k}(\bX_i)\right\}^2\\
&=\mathop{\arg\min}_{\balpha\in\mathbb{R}^{K}}\frac{1}{K}\left\Vert\frac{1}{n}\sum_{i=1}^{n}\balpha^\top\bS_K(Y_i)\bV_{K}(\bX_i)-\frac{1}{N-n}\sum_{i=n+1}^{N}\bV_{K}(\bX_i)\right\Vert_{2}^2.
\end{aligned}
\end{equation}
This yields the sieve matching (SiM) density ratio estimator $\widehat{\rho}_{N}(y)=\widehat{\balpha}_{K}^\top\bS_{K}(y)$.

\begin{remark}
Common choices for $\{s_j(y)\}_{j=1}^{\infty}$ and $\{v_{k}(\bx)\}_{k=1}^{\infty}$ include power series, B-splines, trigonometric polynomials, and wavelets.
\end{remark}

Substituting $\widehat{\rho}_{N}$ into \eqref{eq:ipw}, we define the continuous-response SDRW estimator $\widehat{\btheta}_{N,\text{cSDRW}}$ as the solution to
\begin{align}\label{csiw}
\frac{1}{n}\sum_{i=1}^{n}\widehat{\rho}_{N}(Y_i)\bG(\bX_i,Y_i,\btheta)=\boldsymbol{0}.
\end{align}
The estimator $\widehat{\btheta}_{N,\text{cSDRW}}$ is computationally simple, as \eqref{simopt} has a closed-form solution and \eqref{csiw} can be solved by standard routines such as Newton's method. Moreover, as shown next, it attains the semiparametric efficiency bound.

\subsection{Asymptotic properties}\label{theo:c}
We now establish the uniform convergence rate of $\widehat{\rho}_{N}$, which is of independent interest \citep{sugiyama2012density}, together with the asymptotic normality and semiparametric efficiency of $\widehat{\btheta}_{N,\text{cSDRW}}$. All proofs are deferred to the Supplementary Material. We impose the following regularity conditions.

\begin{assumption}\label{assump:c1}
(1) (Label shift and support coverage) The conditional distributions of $\bX$ given $Y$ coincide under $P$ and $Q$, $p(\bx\mid y)=q(\bx\mid y)$, and $\text{supp}\{q(y)\}\subseteq\text{supp}\{p(y)\}$. (2) (Global identification) The conditional distribution of $Y$ given $\bX$ under $P$ is complete. (3) (Sample proportion) The source sample proportion $n/N$ is fixed at $\pi\in (0,1)$.
\end{assumption}

Completeness in Assumption~\ref{assump:c1}(2) is standard for nonparametric identification in label shift and instrumental variable models \citep{hu2018nonparametric,lee2025doubly,lee2026efficient} and holds for common exponential families \citep{andrews2017examples}. In addition to global identification, we impose a local identification condition on the sieve cross-moment matrix.

\begin{assumption}[Local identification]\label{assump:c2}
For basis functions $\{s_j(y)\}_{j=1}^{\infty}$ and $\{v_k(\bx)\}_{k=1}^{\infty}$, the matrix
\[
\Ab_{K}=E_{P}[\bV_{K}(\bX)\bS_{K}(Y)^\top]\in\mathbb{R}^{K\times K}
\]
is non-singular for every $K\geq 1$, and there exist constants $0<C_{\min}<C_{\max}<\infty$ such that
\[
C_{\min}\leq\lambda_{\min}(\Ab_{K}^\top\Ab_{K})\leq\lambda_{\max}(\Ab_{K}^\top\Ab_{K})\leq C_{\max}.
\]
\end{assumption}
This condition is standard in sieve estimation \citep{ai2003efficient,chen2009efficient}. Next, define
\[
\bb(\bx,\btheta)=\frac{E_{P}[\bG(\bx,Y,\btheta)\rho^2(Y)+\ba(Y,\btheta)\rho(Y)\mid\bX=\bx]}{E_{P}[\rho^2(Y)+\pi/(1-\pi)\rho(Y)\mid\bX=\bx]},
\]
where $\ba(y,\btheta)$ is the solution to
\begin{align}\label{inteq}
E_{P}\left\{\frac{E_{P}[\bG(\bX,Y,\btheta)\rho^2(Y)+\ba(Y,\btheta)\rho(Y)\mid\bX]}{E_{P}[\rho^2(Y)+\pi/(1-\pi)\rho(Y)\mid\bX]}\Bigg|Y=y\right\}=E_{P}\left[\bG(\bX,Y,\btheta)\mid Y=y\right].
\end{align}
The term $\bb(\bx,\btheta)$ arises from the efficient influence function under label shift. Let $P_Y$ denote the marginal distribution of $Y$ under $P$. We impose standard regularity conditions on \eqref{inteq}, assuming that $\rho(y) > 0$ with $\rho \in L^2(P_Y)$, $\bG(\bx, y, \btheta)$ is measurable and square-integrable, the denominators in \eqref{inteq} are bounded away from zero almost surely, and all conditional expectations are continuous. Under the further condition that the integral operator on the left-hand side of \eqref{inteq} is Hilbert--Schmidt and injective on $L^2(P_Y)$ with $E_{P}[\bG(\bX,Y,\btheta)\mid Y=y]$ in its range, \eqref{inteq} admits a unique solution $\ba(y, \btheta)\in L^2(P_Y)$ \citep{kanwal2013linear}.

\begin{assumption}\label{assump:c3}
(1) The density ratio $\rho(y)$ lies in $\bLambda^{s_1}(\mathcal{Y})$, and each component of $\bb(\bx,\btheta)$ lies in $\bLambda^{s_2}(\mathcal{X})$. (2) $\sup_{\btheta\in\bTheta}E_{P}[\Vert\bb(\bX,\btheta)\Vert_2^2]<\infty$. (3) The supports $\mathcal{Y}$ and $\mathcal{X}$ are compact, and the marginal density of $\bX$ under $P$ is bounded away from zero on $\mathcal{X}$. (4) The basis functions $\{v_{k}(\bx)\}_{k=1}^{\infty}$ are uniformly bounded.
\end{assumption}

\begin{remark}
Compact supports in Assumption~\ref{assump:c3}(3) are standard in sieve estimation \citep{powell1981approximation,newey1997convergence} and are likewise assumed in \citet{lee2025doubly} and \citet{lee2026efficient} to control uniform approximation errors. Uniformly bounded bases in Assumption~\ref{assump:c3}(4) include B-splines, trigonometric polynomials, and wavelets.
\end{remark}

Let $\zeta_{Y}(K)=\sup_{y\in\mathcal{Y}}\Vert \bS_{K}(y)\Vert_2$. We impose the following growth conditions on the sieve dimension $K$.

\begin{assumption}\label{assump:c4}
For total sample size $N$, covariate dimension $d_x$, sieve order $K$, and smoothness orders $s_1>2$ and $s_2>d_x$, as $N\rightarrow \infty$,
\[
K^3\zeta_{Y}^2(K)=o(N),\quad \zeta_{Y}(K)=o(K^{\min(s_1/2-3/4,\,s_2/d_x-1)}),\quad N^{1/2}K^{-s_1+1-s_2/d_x}\zeta_{Y}^2(K)=o(1).
\]
\end{assumption}

For uniformly bounded bases $\{s_j(y)\}$, Assumption~\ref{assump:c4} holds when $s_1>5/2$, $s_2>3d_x/2$, and $N^{1/\{2(s_1-2+s_2/d_x)\}}\ll K\ll N^{1/4}$. For orthonormal polynomials, it holds when $s_1>7/2$, $s_2>2d_x$, and $N^{1/\{2(s_1-3+s_2/d_x)\}}\ll K \ll N^{1/5}$.

Decomposing the estimation error of $\widehat{\rho}_{N}(y)$ as follows,
$$
\widehat{\rho}_{N}(y)-\rho(y)=\underbrace{\widehat{\rho}_{N}(y)-\rho^*(y)}_{\text{random error}}+\underbrace{\rho^*(y)-\rho(y)}_{\text{approximation error}},\ \rho^*(y)=\balpha_{K}^{*^\top}\bS_{K}(y),
$$ 
we obtain the uniform convergence rate of $\widehat{\rho}_N$.

\begin{lemma}\label{nonpara-rate}
Under Assumptions~\ref{assump:c1}--\ref{assump:c4},
\[
\sup_{y\in\mathcal{Y}}\vert\widehat{\rho}_{N}(y)-\rho(y)\vert=O_{P}\left\{ K^{-s_1+1}\zeta_{Y}^{2}(K)+K\zeta_{Y}(K)N^{-1/2}\right\}.
\]
\end{lemma}

\begin{remark}
Compared with kernel mean matching \citep{zhang2013domain} and L2IWE \citep{nguyen2016continuous}, the SiM estimator requires only $O(NK^2+K^3)=o(N^{3/2})$ operations under Assumption~\ref{assump:c4}, admits a closed-form least-squares solution without iterative kernel tuning, and imposes no parametric conditional model. Unlike the kernel-based density ratio estimator of \citet{lee2026efficient}, it involves neither an integral equation nor a response grid.
\end{remark}

\begin{assumption}\label{assump:c5}
The estimating function $\bG(\bX,Y,\btheta)$ satisfies the following conditions.
(1) $\btheta^*$ is the unique solution to $E_{Q}[\bG(\bX,Y,\btheta)]=\boldsymbol{0}$. (2) For almost every $(\bx,y)$, $\bG(\bx,y,\btheta)$ is continuous on a compact set $\bTheta$ containing $\btheta^*$ and continuously differentiable in a neighbourhood $\mathcal{N}$ of $\btheta^*$, with $E_{P}[\sup_{\btheta\in\mathcal{N}}\Vert\partial\bG(\bX,Y,\btheta)/\partial\btheta^\top\Vert_2]<\infty$. Moreover, $E_{Q}[\partial \bG(\bX,Y,\btheta)/\partial \btheta^\top]$ is continuous and invertible on $\mathcal{N}$, and its value at $\btheta^{*}$ is denoted by $\Mb$. (3) $E_{P}[\sup_{\btheta\in\bTheta}\Vert\bG(\bX,Y,\btheta)\Vert_2^2]<\infty$.
\end{assumption}

\begin{theorem}\label{geeeff}
Under Assumptions~\ref{assump:c1}--\ref{assump:c5},
\[
\sqrt{n}\left(\widehat{\btheta}_{N,\text{cSDRW}}-\btheta^*\right)\overset{d}{\rightarrow}\mathcal{N}(\boldsymbol{0},\Mb^{-1}\bSigma_{cont}\Mb^{-\top}),
\]
where $\Mb=E_{Q}[\partial \bG(\bX,Y,\btheta^*)/\partial \btheta^\top]$ and
\[
\bSigma_{cont}=E_{Q}\left[\rho(Y)\{\bG(\bX,Y,\btheta^{*})-\bb(\bX,\btheta^*)\}^{\otimes 2}\right]+\frac{\pi}{1-\pi}E_{Q}\left[\bb(\bX,\btheta^*)^{\otimes 2}\right].
\]
\end{theorem}

To establish the asymptotic optimality of $\widehat{\btheta}_{N,\text{cSDRW}}$, we recall the semiparametric efficiency bound of \citet{lee2025doubly} for regular and asymptotically linear estimators.

\begin{definition}
An estimator $\widehat{\btheta}_n$ of $\btheta^*$ is (i) regular if, for every $\ba\in\mathbb{R}^{d}$, $\btheta_n = \btheta^{*} + \ba/\sqrt{n}$, and each local data-generating law $P_{\btheta_n}$, $\sqrt{n}(\widehat{\btheta}_n-\btheta_n)$ converges in distribution under $P_{\btheta_n}$ to a limit $\bD$ independent of $\ba$, and (ii) asymptotically linear if $\sqrt{n}(\widehat{\btheta}_n-\btheta^*)-n^{-1/2}\sum_{i=1}^{n}\bphi(\bZ_i)\xrightarrow{p}\boldsymbol{0}$ for some influence function $\bphi(\cdot)$.
\end{definition}

\begin{lemma}[\citealp{lee2025doubly}]\label{effi}
Let $\widehat{\btheta}_{N}$ be any regular and asymptotically linear estimator of $\btheta^*$ based on $\mathcal{D}_P$ and $\mathcal{D}_Q$ with fixed proportion $\pi=n/N\in(0,1)$. Then
\[
\lim_{n\rightarrow\infty}\operatorname{Cov}\left\{\sqrt{n}\left(\widehat{\btheta}_{N}-\btheta^*\right)\right\}\succeq\Mb^{-1}\bSigma_{cont}\Mb^{-\top},
\]
where $\Mb$ and $\bSigma_{cont}$ are defined in Theorem~\ref{geeeff}.
\end{lemma}

Lemma~\ref{effi} restates the semiparametric efficiency bound of \citet{lee2025doubly} in our notation. Combined with Theorem~\ref{geeeff}, it shows that the asymptotic variance or covariance matrix of $\widehat{\btheta}_{N,\text{cSDRW}}$ attains this bound. \citet{lee2026efficient} attain the same bound through a multi-stage procedure, whereas $\widehat{\btheta}_{N,\text{cSDRW}}$ achieves it via a single closed-form sieve projection.

\subsection{Asymptotic variance and covariance estimation}\label{sec:var}
The asymptotic variance or covariance matrix in Theorem~\ref{geeeff} depends on $\bb(\bx,\btheta^*)$, which is defined implicitly through \eqref{inteq}. Solving an empirical version of \eqref{inteq} would reintroduce an ill-posed inverse problem, so we instead exploit the orthogonality condition underlying Theorem~\ref{geeeff},
\[
E_P\{\bG(\bX,Y,\btheta^*)-\bb(\bX,\btheta^*)\mid Y\}=\boldsymbol{0}.
\]
Enforcing orthogonality of $\bG-\bb_K$ to $\bS_K(Y)$ for $\bb_K$ in the span of $\bV_K(\bx)$ yields the closed-form sieve projection
\[
\bb_K(\bx)=\Gb_K\Ab_K^{-1}\bV_K(\bx),
\]
with $\Gb_K=E_P[\bG(\bX,Y,\btheta^*)\bS_K(Y)^\top]$, which solves a conditional moment restriction with instrument $Y$ \citep{newey2003instrumental,ai2003efficient} and satisfies $\|\bb_K-\bb\|_{L^2(P)}=O(K^{-s_2/d_x})$ under the conditions of Theorem~\ref{thm:var}.

Let $\widehat{\btheta}=\widehat{\btheta}_{N,\text{cSDRW}}$, $\widehat{\Ab}_K=n^{-1}\sum_{i=1}^{n}\bV_K(\bX_i)\bS_K(Y_i)^\top$, $\widehat{\Gb}_K=n^{-1}\sum_{i=1}^{n}\bG(\bX_i,Y_i,\widehat{\btheta})\bS_K(Y_i)^\top$, $\widehat{\bb}_K(\bx)=\widehat{\Gb}_K\widehat{\Ab}_K^{-1}\bV_K(\bx)$, and $\widehat{\Mb}=n^{-1}\sum_{i=1}^{n}\widehat{\rho}_N(Y_i)\,\partial\bG(\bX_i,Y_i,\widehat{\btheta})/\partial\btheta^\top$. When distinct basis dimensions $K_x\geq K_y$ are used in practice, $\widehat{\Ab}_K^{-1}$ is replaced by $(\widehat{\Ab}_K^\top\widehat{\Ab}_K)^{-1}\widehat{\Ab}_K^\top$. Using $E_Q[\rho(Y)h(\bX,Y)]=E_P[\rho(Y)^2h(\bX,Y)]$, we estimate $\bSigma_{cont}$ by
\begin{equation}\label{sandwich}
\widehat{\bSigma}_{cont}=\frac{1}{n}\sum_{i=1}^{n}\widehat{\rho}_N(Y_i)^2\{\bG(\bX_i,Y_i,\widehat{\btheta})-\widehat{\bb}_K(\bX_i)\}^{\otimes 2}+\frac{\pi}{1-\pi}\cdot\frac{1}{N-n}\sum_{i=n+1}^{N}\widehat{\bb}_K(\bX_i)^{\otimes 2}.
\end{equation}
The asymptotic variance or covariance matrix of $\sqrt{n}(\widehat{\btheta}-\btheta^*)$ is estimated by $\widehat{\Vb}_{cont}=\widehat{\Mb}^{-1}\widehat{\bSigma}_{cont}\widehat{\Mb}^{-\top}$, and that of $\widehat{\btheta}$ by $n^{-1}\widehat{\Vb}_{cont}$. Formula \eqref{sandwich} coincides with the two-step sandwich estimator by treating the sieve dimension $K$ as fixed \citep{newey1994large,newey1994asymptotic,ackerberg2012practical} and reuses $\widehat{\Ab}_K$ from point estimation.

\begin{theorem}\label{thm:var}
Suppose Assumptions~\ref{assump:c1}--\ref{assump:c5} hold and the largest eigenvalues of $E_P[\bS_K(Y)\bS_K(Y)^\top]$ and $E_P[\bV_K(\bX)\bV_K(\bX)^\top]$ are bounded uniformly in $K$. Then $\widehat{\bSigma}_{cont}\xrightarrow{p}\bSigma_{cont}$ and $\widehat{\Mb}\xrightarrow{p}\Mb$.
\end{theorem}

The uniform eigenvalue condition is standard in series estimation \citep{newey1997convergence} and holds for B-splines and orthonormal polynomials on compact supports. Theorem~\ref{thm:var} ensures that asymptotic variance or covariance matrix estimation shares the same computational complexity as point estimation, whereas the standard errors in \citet{lee2026efficient} rely on numerical solutions to integral equations. 

Let $z_{\gamma}$ and $\chi^2_{q}(\gamma)$ denote the $\gamma$-quantiles of $\mathcal{N}(0,1)$ and $\chi^2_q$. By Theorems~\ref{geeeff} and~\ref{thm:var}, an asymptotic $1-\alpha$ confidence interval for the $j$th component of $\btheta^*$ is $\widehat{\theta}_j\pm z_{1-\alpha/2}\{(\widehat{\Vb}_{cont})_{jj}/n\}^{1/2}$, where $(\widehat{\Vb}_{cont})_{jj}$ is the $j$th diagonal entry of $\widehat{\Vb}_{cont}$. For a $q\times d$ matrix $\Rb$ of full row rank $q$, the level-$\alpha$ Wald test rejects $H_0:\Rb\btheta^*=\br$ when $n(\Rb\widehat{\btheta}-\br)^\top(\Rb\widehat{\Vb}_{cont}\Rb^\top)^{-1}(\Rb\widehat{\btheta}-\br)>\chi^2_{q}(1-\alpha)$.

\section{Label shift domain adaptation with discrete \texorpdfstring{$Y$}{Y}}\label{discrete}
\subsection{Methodology}
When $Y$ takes discrete values in $\mathcal{Y}=\{1,\ldots,J\}$, the density ratio reduces to $\brho=(\rho_1,\ldots,\rho_J)^\top\in\mathbb{R}^{J}$ with $\rho_j=Q(Y=j)/P(Y=j)$. Writing $\mathbb{I}_{J}(y)=(\mathbb{I}(y=1),\ldots,\mathbb{I}(y=J))^\top$ so that $\rho(y)=\brho^\top\mathbb{I}_{J}(y)$, we choose $J^*\geq J$ test functions $\bU_{J^*}(\bx)=(u_1(\bx),\ldots,u_{J^*}(\bx))^\top$, for which the moment equations
\[
E_{P}[\brho^\top\mathbb{I}_{J}(Y)\bU_{J^*}(\bX)]=E_{Q}[\bU_{J^*}(\bX)]
\]
uniquely determine $\brho$ whenever $E_{P}[\bU_{J^*}(\bX)\mathbb{I}_{J}(Y)^\top]\in\mathbb{R}^{J^*\times J}$ has full column rank. Their sample analogue is
\begin{align}\label{empbalancing2}
\frac{1}{n}\sum_{i=1}^{n}\brho^\top\mathbb{I}_{J}(Y_i)u_j(\bX_i)-\frac{1}{N-n}\sum_{i=n+1}^{N}u_{j}(\bX_i)=0,\qquad j=1,\ldots,J^*,
\end{align}
and we estimate $\brho$ by least squares:
\begin{equation}\label{simopt2}
\begin{aligned}
\widehat{\brho}_{N}&=\mathop{\arg\min}_{\brho\in\mathbb{R}^{J}}\frac{1}{J^*}\sum_{j=1}^{J^*}\left\{\frac{1}{n}\sum_{i=1}^{n}\brho^\top\mathbb{I}_{J}(Y_i)u_j(\bX_i)-\frac{1}{N-n}\sum_{i=n+1}^{N}u_{j}(\bX_i)\right\}^2\\
&=\mathop{\arg\min}_{\brho\in\mathbb{R}^{J}}\frac{1}{J^*}\left\Vert\frac{1}{n}\sum_{i=1}^{n}\brho^\top\mathbb{I}_{J}(Y_i)\bU_{J^*}(\bX_i)-\frac{1}{N-n}\sum_{i=n+1}^{N}\bU_{J^*}(\bX_i)\right\Vert_{2}^2.
\end{aligned}
\end{equation}

\begin{remark}
Choosing $J^*>J$ relaxes the full-rank requirement on $\{u_j\}_{j=1}^{J^*}$, whereas an excessively large $J^*$ inflates the condition number in \eqref{simopt2}. We recommend taking $J^*$ moderately larger than $J$ in practice.
\end{remark}

The discrete-response SDRW estimator $\widehat{\btheta}_{N,\text{dSDRW}}$ is then obtained by solving
\[
\frac{1}{n}\sum_{i=1}^{n}\widehat{\brho}_{N}^\top\mathbb{I}_{J}(Y_i)\bG(\bX_i,Y_i,\btheta)=\boldsymbol{0}.
\]

\subsection{Asymptotic properties}
\begin{assumption}[Local identification]\label{assump:d1}
For $\{u_j(\bx)\}_{j=1}^{J^*}$, the matrix $\Bb=E_{P}[\bU_{J^*}(\bX)\mathbb{I}_{J}(Y)^\top]\in\mathbb{R}^{J^*\times J}$ has full column rank.
\end{assumption}

\begin{assumption}\label{assump:d2}
$E_{Q}[\bU_{J^*}(\bX)\bU_{J^*}(\bX)^\top]$ and $E_{Q}[\rho(Y)\bU_{J^*}(\bX)\bU_{J^*}(\bX)^\top]$ exist and are positive definite.
\end{assumption}

\begin{lemma}\label{dlemma}
Under Assumptions~\ref{assump:c1}, \ref{assump:d1}, and~\ref{assump:d2},
\[
\sqrt{N}(\widehat{\brho}_{N}-\brho)\xrightarrow{d}\mathcal{N}\left\{\boldsymbol{0},\,(\Bb^\top\Bb)^{-1}\Bb^\top\bSigma_{\brho}\Bb(\Bb^\top\Bb)^{-1}\right\},
\]
where $\bSigma_{\brho}=\pi^{-1}\Var_{P}\{\rho(Y)\bU_{J^*}(\bX)\}+(1-\pi)^{-1}\Var_{Q}\{\bU_{J^*}(\bX)\}$.
\end{lemma}

\begin{theorem}\label{thm:disc}
Under the assumptions of Lemma~\ref{dlemma} and Assumption~\ref{assump:c5},
\[
\sqrt{n}(\widehat{\btheta}_{N,\text{dSDRW}}-\btheta^{*})\xrightarrow{d}\mathcal{N}(\boldsymbol{0},\Mb^{-1}\bSigma_{disc}\Mb^{-\top}),
\]
where $\Mb$ is defined in Assumption~\ref{assump:c5}(2), $\Mb_{G}=E_{P}[\bG(\bX,Y,\btheta^*)\mathbb{I}_{J}(Y)^\top]$, and
\begin{align*}
\bSigma_{disc}&=E_{Q}\big[\rho(Y)\{\bG(\bX,Y,\btheta^*)-\Mb_{G}(\Bb^\top\Bb)^{-1}\Bb^\top\bU_{J^*}(\bX)\}^{\otimes 2}\big]\\
&\hspace{60mm}+\frac{\pi}{1-\pi}E_{Q}\Big[\{\Mb_{G}(\Bb^\top\Bb)^{-1}\Bb^\top\bU_{J^*}(\bX)\}^{\otimes 2}\Big].
\end{align*}
\end{theorem}

Although $\widehat{\btheta}_{N,\text{dSDRW}}$ does not generally attain the semiparametric efficiency bound for fixed $J^*$, it is $\sqrt{n}$-consistent, requires no working models, and outperforms flexible estimators when their working models are misspecified.

\begin{remark}
For discrete responses, the procedure of \citet{lee2026efficient} reduces the integral equation to a finite linear system and attains the semiparametric efficiency bound when the conditional class probabilities $P(Y = j \mid \bm{X})$ are estimated at a rate faster than $n^{-1/4}$. For fixed $J^*$, $\widehat{\btheta}_{N,\text{dSDRW}}$ does not attain this bound because it avoids estimating conditional class probabilities altogether. Instead, it estimates only the $J$-dimensional vector $\brho$ from a single linear least-squares problem, offering numerical stability and simple implementation.
\end{remark}

\subsection{Asymptotic variance and covariance estimation}\label{sec:dvar}
In Theorem~\ref{thm:disc}, $\Mb_G(\Bb^\top\Bb)^{-1}\Bb^\top\bU_{J^*}(\bx)$ plays the role of $\bb_K(\bx)$ in Section~\ref{sec:var} with $\bS_K$ and $\bV_K$ replaced by $\mathbb{I}_J$ and $\bU_{J^*}$. Let $\widehat{\btheta}=\widehat{\btheta}_{N,\text{dSDRW}}$, $\widehat{\rho}_N(y)=\widehat{\brho}_N^\top\mathbb{I}_J(y)$, $\widehat{\Bb}=n^{-1}\sum_{i=1}^{n}\bU_{J^*}(\bX_i)\mathbb{I}_J(Y_i)^\top$, $\widehat{\Mb}_G=n^{-1}\sum_{i=1}^{n}\bG(\bX_i,Y_i,\widehat{\btheta})\mathbb{I}_J(Y_i)^\top$, $\widehat{\bb}_J(\bx)=\widehat{\Mb}_G(\widehat{\Bb}^\top\widehat{\Bb})^{-1}\widehat{\Bb}^\top\bU_{J^*}(\bx)$, and $\widehat{\Mb}=n^{-1}\sum_{i=1}^{n}\widehat{\rho}_N(Y_i)\,\partial\bG(\bX_i,Y_i,\widehat{\btheta})/\partial\btheta^\top$. Define
\begin{equation}\label{sandwich-disc}
\widehat{\bSigma}_{disc}=\frac{1}{n}\sum_{i=1}^{n}\widehat{\rho}_N(Y_i)^2\{\bG(\bX_i,Y_i,\widehat{\btheta})-\widehat{\bb}_J(\bX_i)\}^{\otimes 2}+\frac{\pi}{1-\pi}\cdot\frac{1}{N-n}\sum_{i=n+1}^{N}\widehat{\bb}_J(\bX_i)^{\otimes 2}.
\end{equation}
The asymptotic variance or covariance matrix of $\sqrt{n}(\widehat{\btheta}-\btheta^*)$ is estimated by $\widehat{\Vb}_{disc}=\widehat{\Mb}^{-1}\widehat{\bSigma}_{disc}\widehat{\Mb}^{-\top}$, and that of $\widehat{\btheta}$ by $n^{-1}\widehat{\Vb}_{disc}$.

\begin{theorem}\label{thm:discvar}
Under the assumptions of Theorem~\ref{thm:disc}, $\widehat{\bSigma}_{disc}\xrightarrow{p}\bSigma_{disc}$ and $\widehat{\Mb}\xrightarrow{p}\Mb$.
\end{theorem}

With Theorem~\ref{thm:disc}, we can construct confidence intervals $\widehat{\theta}_j\pm z_{1-\alpha/2}\{(\widehat{\Vb}_{disc})_{jj}/n\}^{1/2}$ and Wald tests for $H_0:\Rb\btheta^*=\br$ directly as in Section~\ref{sec:var} with $\widehat{\Vb}_{cont}$ replaced by $\widehat{\Vb}_{disc}$.

\section{Simulation study}\label{simulation}

\subsection{Overview}
We evaluate the finite-sample performance of SDRW for continuous responses, covering the target mean (Section~\ref{sim:cont}), target linear regression coefficients (Section~\ref{sim:linear}), and statistical inference (Section~\ref{sim:var}). Section~S7 of the Supplementary Material reports a binary-response study comparing SDRW with \citet{pmlr-v80-lipton18a} and \citet{DBLP:conf/iclr/Azizzadenesheli19}, together with further results for the efficient estimator of \citet{lee2026efficient}.

\subsection{Experiments for continuous response mean}\label{sim:cont}
We first estimate the target mean $\theta^* = E_Q[Y]$ and compare SDRW against three competing methods: the doubly flexible (DF) and singly flexible (SF) estimators of \citet{lee2025doubly}, and the multi-stage efficient estimator (Eff26) of \citet{lee2026efficient}. Here DF specifies working models for both $\rho(y)$ and $p(y \mid \bm{x})$, SF combines kernel regression for conditional expectations with a working model for $\rho(y)$, and Eff26 updates SF using a kernel-smoothed density ratio estimate from a preliminary SF fit. We denote DF and SF by DF(T), SF(T) under the true working density ratio and by DF(F), SF(F) under a misspecified working density ratio.

For total sample size $N$, we draw $n=N/2$ source observations from $P$ and $N-n=N/2$ target observations from $Q$ according to
\begin{equation}
\begin{aligned}\label{datagen_con}
P:\quad & Y \sim \mathcal{N}(0, 1), \qquad \bm{X} \mid Y \sim \mathcal{N}(Y\bm{\beta}, \mathbf{I}_{d_x}), \\
Q:\quad & Y \sim \mathcal{N}(1, 1), \qquad \bm{X} \mid Y \sim \mathcal{N}(Y\bm{\beta}, \mathbf{I}_{d_x}),
\end{aligned}
\end{equation}
where $d_x=4$ and $\bbeta=(0.5,-0.5,1,1)^\top$, so that $\theta^* = 1$ and the true density ratio is $\rho(y)=\exp(y-0.5)$. For DF(F) and SF(F), we specify the misspecified working ratio $\rho^\circ(y)\propto\min[\max\{\exp(-0.8-2y),\,0.05\},\,20]$, normalized to have sample mean one on the source sample. Implementation details are given in Sections~S7.1 and~S7.5 of the Supplementary Material. We vary $N\in\{100,200,400,800,1600,3200\}$ over $2{,}000$ replications, for which the Monte Carlo standard error of an empirical coverage probability near $0.95$ is about $0.005$.

Table~\ref{tab:estimation_results_continuous} reports the Monte Carlo standard deviation (SD), bias (Bias), and mean squared error (MSE). Across all sample sizes, SDRW outperforms DF and improves upon SF(T) in MSE without requiring any working model. Although Eff26 eliminates the sensitivity of SF to the working density ratio and attains slightly smaller SD for $N \ge 200$, it exhibits a larger finite-sample bias, resulting in higher MSE than SDRW at every $N$. As $N$ grows, the biases and SDs of SDRW, DF(T), and SF(T) decrease steadily towards zero, whereas DF(F) and SF(F) retain persistent biases across sample sizes. Moreover, SDRW is substantially faster to compute, averaging $0.21$ seconds per replication at $N = 3200$, compared with $0.75$ seconds for DF and $26.3$ seconds for SF (Table~S3 in the Supplementary Material), while Eff26 is even more costly as it solves the integral equations of SF at least twice.

\begin{table}[!t]
\tbl{Performance comparison of estimators across total sample sizes $N$ for continuous $Y$, over $2{,}000$ replications}{%
{\footnotesize
\begin{tabular}[t]{ccrrr}
\hline
$N$ & Method & SD & Bias & MSE \\
\hline
\multirow{6}{*}{100}
 & DF(T)  & 0.3277 & -0.0920 & 0.1158 \\
 & DF(F)  & 0.2636 & -0.2544 & 0.1342 \\
 & SF(T)  & 0.2217 & -0.0721 & 0.0543 \\
 & SF(F)  & 0.2889 & -0.0357 & 0.0847 \\
 & Eff26  & 0.2176 & -0.0886 & 0.0552 \\
 & SDRW   & 0.2133 & -0.0444 & 0.0475 \\[3pt]
\multirow{6}{*}{200}
 & DF(T)  & 0.2384 & -0.0452 & 0.0589 \\
 & DF(F)  & 0.1868 & -0.2500 & 0.0974 \\
 & SF(T)  & 0.1585 & -0.0518 & 0.0278 \\
 & SF(F)  & 0.1933 & -0.0653 & 0.0416 \\
 & Eff26  & 0.1540 & -0.0674 & 0.0283 \\
 & SDRW   & 0.1561 & -0.0251 & 0.0250 \\[3pt]
\multirow{6}{*}{400}
 & DF(T)  & 0.1724 & -0.0219 & 0.0302 \\
 & DF(F)  & 0.1267 & -0.2398 & 0.0736 \\
 & SF(T)  & 0.1100 & -0.0307 & 0.0131 \\
 & SF(F)  & 0.1257 & -0.0703 & 0.0207 \\
 & Eff26  & 0.1046 & -0.0468 & 0.0131 \\
 & SDRW   & 0.1136 & -0.0101 & 0.0130 \\
\hline
\end{tabular}\qquad
\begin{tabular}[t]{ccrrr}
\hline
$N$ & Method & SD & Bias & MSE \\
\hline
\multirow{6}{*}{800}
 & DF(T)  & 0.1240 & -0.0098 & 0.0155 \\
 & DF(F)  & 0.0884 & -0.2376 & 0.0643 \\
 & SF(T)  & 0.0812 & -0.0217 & 0.0071 \\
 & SF(F)  & 0.0866 & -0.0779 & 0.0136 \\
 & Eff26  & 0.0763 & -0.0366 & 0.0072 \\
 & SDRW   & 0.0805 & -0.0019 & 0.0065 \\[3pt]
\multirow{6}{*}{1600}
 & DF(T)  & 0.0896 & -0.0061 & 0.0081 \\
 & DF(F)  & 0.0625 & -0.2423 & 0.0626 \\
 & SF(T)  & 0.0580 & -0.0182 & 0.0037 \\
 & SF(F)  & 0.0624 & -0.0865 & 0.0114 \\
 & Eff26  & 0.0546 & -0.0331 & 0.0041 \\
 & SDRW   & 0.0588 & -0.0016 & 0.0035 \\[3pt]
\multirow{6}{*}{3200}
 & DF(T)  & 0.0632 & -0.0010 & 0.0040 \\
 & DF(F)  & 0.0446 & -0.2398 & 0.0595 \\
 & SF(T)  & 0.0406 & -0.0124 & 0.0018 \\
 & SF(F)  & 0.0429 & -0.0893 & 0.0098 \\
 & Eff26  & 0.0377 & -0.0264 & 0.0021 \\
 & SDRW   & 0.0418 &  0.0018 & 0.0017 \\
\hline
\end{tabular}}}
\label{tab:estimation_results_continuous}
\begin{tabnote}
For scalar $\theta^*$, $\mathrm{SD} = \{(B - 1)^{-1}\sum_{b=1}^B (\widehat{\theta}^{(b)} - \bar{\theta})^2\}^{1/2}$, $\mathrm{Bias} = \bar{\theta} - \theta^*$, and $\mathrm{MSE} = \mathrm{Bias}^2 + \mathrm{SD}^2$, where $\widehat{\theta}^{(b)}$ is the estimate in replication $b$ ($B = 2{,}000$) and $\bar{\theta} = B^{-1}\sum_{b=1}^B \widehat{\theta}^{(b)}$. Estimator labels are defined in Section~\ref{sim:cont}.
\end{tabnote}
\end{table}

\subsection{Experiments for linear regression coefficients}\label{sim:linear}
The second experiment considers the target least-squares regression coefficient $\btheta^*\in\mathbb{R}^{d_x}$ defined by $\bG(\bX,Y,\btheta)=\bX(Y-\bX^\top\btheta)$. Data are generated from \eqref{datagen_con} with $\bbeta=(0.5,-0.5,1,1)^\top$, $n=N/2$, and $N\in\{100,200,400,800,1600,3200\}$ over $2{,}000$ replications. Since $E_Q[\bX\bX^\top]=\mathbf{I}_{d_x}+2\bbeta\bbeta^\top$ and $E_Q[\bX Y]=2\bbeta$, the true parameter vector is $\btheta^*=2\bbeta/(1+2\|\bbeta\|_2^2)=(1/6,-1/6,1/3,1/3)^\top$. Implementation details are given in Section~S7.1 of the Supplementary Material, with DF(F) and SF(F) using the same misspecified ratio $\rho^\circ(y)$ as in Section~\ref{sim:cont}.

Table~\ref{tab:estimation_results_linear} summarizes the vector-level SD, Bias, and MSE for $\bm{\theta}^*$. For $N \ge 200$, SDRW achieves much smaller bias than both SF(T) and Eff26 while maintaining comparable SD and MSE. Under working-model misspecification, DF(F) and SF(F) suffer severe small-sample variance inflation and remain less accurate than SDRW across all sample sizes. Moreover, at $N = 3200$, SDRW averages $0.009$ seconds per replication, compared with $1.79$ seconds for DF and $27.9$ seconds for SF, with Eff26 again more costly than SF.

\begin{table}[!t]
\tbl{Estimation of the target linear regression coefficient $\btheta^*$ across total sample sizes $N$, over $2{,}000$ replications}{%
{\footnotesize
\begin{tabular}[t]{ccrrr}
\hline
$N$ & Method & SD & Bias & MSE \\
\hline
\multirow{6}{*}{100}
 & DF(T)  & 0.2489 & 0.0244 & 0.0625 \\
 & DF(F)  & 5.2776 & 0.0820 & 27.8598 \\
 & SF(T)  & 0.2585 & 0.0769 & 0.0727 \\
 & SF(F)  & 0.7902 & 0.0521 & 0.6271 \\
 & Eff26  & 0.2542 & 0.0964 & 0.0739 \\
 & SDRW   & 0.3171 & 0.0369 & 0.1019 \\[3pt]
\multirow{6}{*}{200}
 & DF(T)  & 0.1696 & 0.0119 & 0.0289 \\
 & DF(F)  & 0.3662 & 0.0106 & 0.1342 \\
 & SF(T)  & 0.1675 & 0.0528 & 0.0309 \\
 & SF(F)  & 0.4719 & 0.0297 & 0.2236 \\
 & Eff26  & 0.1648 & 0.0658 & 0.0315 \\
 & SDRW   & 0.1801 & 0.0193 & 0.0328 \\[3pt]
\multirow{6}{*}{400}
 & DF(T)  & 0.1200 & 0.0042 & 0.0144 \\
 & DF(F)  & 0.1973 & 0.0118 & 0.0391 \\
 & SF(T)  & 0.1157 & 0.0350 & 0.0146 \\
 & SF(F)  & 0.2945 & 0.0191 & 0.0871 \\
 & Eff26  & 0.1142 & 0.0442 & 0.0150 \\
 & SDRW   & 0.1249 & 0.0093 & 0.0157 \\
\hline
\end{tabular}\qquad
\begin{tabular}[t]{ccrrr}
\hline
$N$ & Method & SD & Bias & MSE \\
\hline
\multirow{6}{*}{800}
 & DF(T)  & 0.0861 & 0.0026 & 0.0074 \\
 & DF(F)  & 0.1261 & 0.0157 & 0.0161 \\
 & SF(T)  & 0.0805 & 0.0266 & 0.0072 \\
 & SF(F)  & 0.1835 & 0.0139 & 0.0339 \\
 & Eff26  & 0.0801 & 0.0331 & 0.0075 \\
 & SDRW   & 0.0873 & 0.0066 & 0.0077 \\[3pt]
\multirow{6}{*}{1600}
 & DF(T)  & 0.0621 & 0.0019 & 0.0039 \\
 & DF(F)  & 0.0857 & 0.0181 & 0.0077 \\
 & SF(T)  & 0.0576 & 0.0205 & 0.0037 \\
 & SF(F)  & 0.1184 & 0.0072 & 0.0141 \\
 & Eff26  & 0.0569 & 0.0255 & 0.0039 \\
 & SDRW   & 0.0620 & 0.0047 & 0.0039 \\[3pt]
\multirow{6}{*}{3200}
 & DF(T)  & 0.0430 & 0.0012 & 0.0018 \\
 & DF(F)  & 0.0589 & 0.0201 & 0.0039 \\
 & SF(T)  & 0.0406 & 0.0154 & 0.0019 \\
 & SF(F)  & 0.0789 & 0.0034 & 0.0062 \\
 & Eff26  & 0.0401 & 0.0196 & 0.0020 \\
 & SDRW   & 0.0462 & 0.0008 & 0.0021 \\
\hline
\end{tabular}}}
\label{tab:estimation_results_linear}
\begin{tabnote}
For $\btheta^*\in\mathbb{R}^{d_x}$, $\mathrm{SD}=\{(B-1)^{-1}\sum_{j=1}^{d_x}\sum_{b=1}^{B}(\widehat{\theta}_j^{(b)}-\bar{\theta}_j)^2\}^{1/2}$, $\mathrm{Bias}=\|\bar{\btheta}-\btheta^*\|_2$ with $\bar{\btheta}=(\bar{\theta}_1,\ldots,\bar{\theta}_{d_x})^\top$, and $\mathrm{MSE}=\mathrm{Bias}^2+\mathrm{SD}^2$, where $\widehat{\theta}_j^{(b)}$ is the estimate in replication $b$ ($B=2{,}000$) and $\bar{\theta}_j=B^{-1}\sum_{b=1}^{B}\widehat{\theta}_j^{(b)}$. Estimator labels are defined in Section~\ref{sim:cont}.
\end{tabnote}
\end{table}

\subsection{Inference}\label{sim:var}
We next evaluate our asymptotic variance or covariance matrix estimator \eqref{sandwich} and the resulting confidence intervals over the $2{,}000$ replications of the two experiments above, together with those of Eff26 \citep{lee2026efficient}, whose standard errors are computed from the estimated efficient influence function. Table~\ref{tab:coverage} reports the bias (Bias), Monte Carlo standard deviation (SD), and empirical coverage probability (CP) of the $95\%$ confidence interval.

\begin{table}[!t]
\tbl{Bias, standard deviation, and empirical coverage of the $95\%$ confidence intervals for SDRW and Eff26, over $2{,}000$ replications}{%
{\footnotesize\setlength{\tabcolsep}{2pt}
\begin{tabular}[t]{@{}ccrrrrrr@{}}
\hline
 & & \multicolumn{3}{c}{Target mean} & \multicolumn{3}{c}{Linear regression} \\
$N$ & Method & Bias & SD & CP & Bias & SD & CP \\
\hline
\multirow{2}{*}{100}
 & SDRW  & -0.0444 & 0.2133 & 0.923 & 0.0369 & 0.3171 & 0.897 \\
 & Eff26 & -0.0886 & 0.2176 & 0.903 & 0.0964 & 0.2542 & 0.920 \\[3pt]
\multirow{2}{*}{200}
 & SDRW  & -0.0251 & 0.1561 & 0.932 & 0.0193 & 0.1801 & 0.908 \\
 & Eff26 & -0.0674 & 0.1540 & 0.899 & 0.0658 & 0.1648 & 0.895 \\[3pt]
\multirow{2}{*}{400}
 & SDRW  & -0.0101 & 0.1136 & 0.951 & 0.0093 & 0.1249 & 0.924 \\
 & Eff26 & -0.0468 & 0.1046 & 0.901 & 0.0442 & 0.1142 & 0.877 \\
\hline
\end{tabular}\hspace{8pt}%
\begin{tabular}[t]{@{}ccrrrrrr@{}}
\hline
 & & \multicolumn{3}{c}{Target mean} & \multicolumn{3}{c}{Linear regression} \\
$N$ & Method & Bias & SD & CP & Bias & SD & CP \\
\hline
\multirow{2}{*}{800}
 & SDRW  & -0.0019 & 0.0805 & 0.959 & 0.0066 & 0.0873 & 0.932 \\
 & Eff26 & -0.0366 & 0.0763 & 0.890 & 0.0331 & 0.0801 & 0.860 \\[3pt]
\multirow{2}{*}{1600}
 & SDRW  & -0.0016 & 0.0588 & 0.943 & 0.0047 & 0.0620 & 0.940 \\
 & Eff26 & -0.0331 & 0.0546 & 0.870 & 0.0255 & 0.0569 & 0.853 \\[3pt]
\multirow{2}{*}{3200}
 & SDRW  & 0.0018  & 0.0418 & 0.955 & 0.0008 & 0.0462 & 0.946 \\
 & Eff26 & -0.0264 & 0.0377 & 0.859 & 0.0196 & 0.0401 & 0.846 \\
\hline
\end{tabular}}}
\label{tab:coverage}
\begin{tabnote}
For linear regression, Bias and SD are defined in Table~\ref{tab:estimation_results_linear}, and CP is the average of the four marginal coverage probabilities.
\end{tabnote}
\end{table}

For SDRW, the bias remains negligible relative to SD in both designs, and the average estimated standard errors closely track the Monte Carlo standard deviations as $N$ increases. Consequently, the empirical coverage of SDRW converges steadily towards the nominal $95\%$ level as $N$ grows. Similarly, for the $5\%$ Wald test of $H_0 : \theta_3^* = \theta_4^*$ in the regression design, the empirical rejection rate approaches the nominal $0.05$ level as the sample size increases, decreasing from $0.084$ at $N = 100$ to $0.050$ at $N = 3200$. By contrast, Eff26 retains a non-negligible finite-sample bias relative to its SD and underestimates the true sampling variability at larger sample sizes. As a result, its empirical coverage falls below the nominal level in both designs.

\section{Real data analysis}\label{realdata}

We illustrate the proposed method with data from the National Health and Nutrition Examination Survey (NHANES) \citep{nhanes}, available at \texttt{https://www.cdc.gov/nchs/nhanes/}. Among the $9{,}339$ participants aged 20--59 in the 2011--2016 cycles with complete dual-energy X-ray absorptiometry measurements, we take VAT area ($\mathrm{cm}^2$) as the response $Y$, with waist circumference (cm) and BMI as covariates $\bX=(X_1,X_2)^\top$. To evaluate point estimates and confidence intervals against known target benchmarks, we draw source and target samples from this cohort via size-biased sampling. In each of $B = 1,000$ replications and for $n \in \{1000, 2000\}$, we draw a source sample of size $n$ with equal probabilities and an independent target sample of size $n$ with replacement, using selection probabilities proportional to $Y$. Target responses are then withheld from all methods. Because the selection probability depends solely on $Y$, the conditional distribution of $\bX$ given $Y$ remains invariant, $p(\bx \mid y) = q(\bx \mid y)$, whereas the marginal distribution of $Y$ shifts with density ratio $\rho(y) = y / E_P[Y]$. Consequently, the population mean VAT area increases from $104.00\,\mathrm{cm}^2$ under $P$ to $135.41\,\mathrm{cm}^2$ under $Q$.

Motivated by clinical thresholds for visceral obesity and abdominal screening \citep{neeland2019visceral, ross2020waist}, we consider six target parameters, whose true values are computed directly under $Q$ over all $9,339$ participants. The first four are the mean VAT area solving $E_Q[Y - \theta] = 0$, the proportions of participants with VAT area exceeding $100$ and $130\,\mathrm{cm}^2$ solving $E_Q[\mathbb{I}(Y > c) - \theta] = 0$ for $c \in \{100, 130\}$, and the subgroup mean VAT area among participants with waist circumference $X_1 \ge 90\,\mathrm{cm}$ solving $E_Q[\mathbb{I}(X_1 \ge 90)(Y - \theta)] = 0$. The remaining two are the positive and negative predictive values of the clinical waist screening rule $X_1 \ge 90\,\mathrm{cm}$ for excess VAT ($Y > 100\,\mathrm{cm}^2$), namely $\mathrm{PPV} = \mathrm{pr}_Q(Y > 100 \mid X_1 \ge 90)$ and $\mathrm{NPV} = \mathrm{pr}_Q(Y \le 100 \mid X_1 < 90)$, which solve $E_Q[\mathbb{I}(X_1 \ge 90)\{\mathbb{I}(Y > 100) - \theta\}] = 0$ and $E_Q[\mathbb{I}(X_1 < 90)\{\mathbb{I}(Y \le 100) - \theta\}] = 0$, respectively.

We compare SDRW with the unadjusted source estimator (Source), DF, SF, and Eff26. We implement SDRW using quadratic polynomial sieves, with basis $(1, Y, Y^2)^{\top}$ for the density ratio and the six monomials of degree at most two in $(X_1, X_2)$ orthonormalized over the pooled sample. Confidence intervals are constructed as in Section~\ref{sec:var}, and further implementation details are given in Section~S1.6 of the Supplementary Material. Without adjustment, the source estimator severely underestimates the target quantities, incurring biases of $-31.3\,\mathrm{cm}^2$ for the mean VAT area, $-21.7$ percentage points for $\mathrm{pr}(Y > 100)$, and $-19.9$ percentage points for $\mathrm{pr}(Y > 130)$. Table~\ref{tab:vat_sel} shows that all four label-shift estimators remove most of this selection bias and achieve comparable root mean squared errors across both sample sizes.

\begin{table}[!t]
\tbl{Root mean squared error, with bias in parentheses, and average computation time per replication for six target VAT parameters under size-biased selection, over $1{,}000$ replications}{%
{\footnotesize\setlength{\tabcolsep}{3.5pt}
\begin{tabular}{@{}clccccccr@{}}
\hline
$n$ & Method & Mean & $\mathrm{pr}(Y>100)$ & $\mathrm{pr}(Y>130)$ & Subgroup mean & PPV & NPV & Time \\
\hline
1000 & SDRW & 3.85 ($-$0.12) & 1.91 ($-$0.01) & 2.64 (0.00) & 4.88 ($-$0.11) & 1.79 (0.01) & 2.96 (0.00) & 0.0011 \\
 & DF & 3.87 ($-$0.27) & 2.23 ($-$0.41) & 2.52 ($-$0.07) & 4.38 (0.31) & 2.04 ($-$0.13) & 2.66 (0.46) & 0.51 \\
 & SF & 3.89 (0.31) & 2.20 ($-$0.07) & 2.54 (0.00) & 4.47 (0.25) & 1.98 ($-$0.13) & 2.73 (0.26) & 0.66 \\
 & Eff26 & 3.49 ($-$0.80) & 2.22 (0.16) & 2.60 ($-$0.26) & 4.01 ($-$1.25) & 1.94 ($-$0.06) & 2.84 ($-$0.18) & 1.23 \\[3pt]
2000 & SDRW & 2.72 ($-$0.21) & 1.40 ($-$0.10) & 1.87 ($-$0.12) & 3.42 ($-$0.18) & 1.26 ($-$0.06) & 2.08 (0.10) & 0.0015 \\
 & DF & 2.50 ($-$0.21) & 1.51 ($-$0.43) & 1.72 ($-$0.17) & 2.80 (0.43) & 1.23 ($-$0.11) & 1.91 (0.55) & 0.82 \\
 & SF & 2.62 (0.23) & 1.54 ($-$0.12) & 1.77 ($-$0.13) & 2.95 (0.21) & 1.32 ($-$0.14) & 1.87 (0.46) & 1.61 \\
 & Eff26 & 2.54 ($-$0.99) & 1.62 ($-$0.02) & 1.87 ($-$0.44) & 2.90 ($-$1.29) & 1.42 ($-$0.14) & 1.94 (0.01) & 2.90 \\
\hline
\end{tabular}}}
\label{tab:vat_sel}
\begin{tabnote}
For each scalar target parameter $\theta^*$, root mean squared error is $\{B^{-1}\sum_{b=1}^B (\widehat{\theta}^{(b)} - \theta^*)^2\}^{1/2}$ and bias is $B^{-1}\sum_{b=1}^B \widehat{\theta}^{(b)} - \theta^*$ ($B = 1{,}000$). Values for the mean and subgroup mean are in $\mathrm{cm}^2$, those for $\mathrm{pr}(Y > 100)$, $\mathrm{pr}(Y > 130)$, PPV, and NPV are in percentage points, and computation time (including standard errors for all six parameters on a single core) is in seconds.
\end{tabnote}
\end{table}

\begin{figure}[!t]
\figwidth=\textwidth
\centerline{\includegraphics[width=0.80\textwidth]{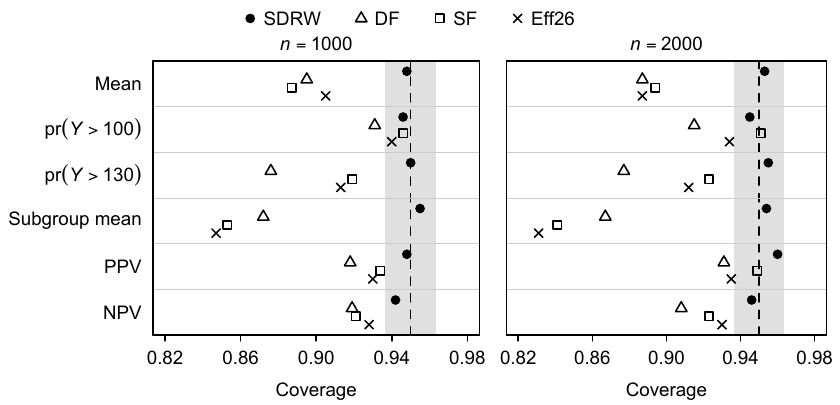}}
\caption{Empirical coverage of the $95\%$ confidence intervals of SDRW (solid circles), DF (triangles), SF (squares) and Eff26 (crosses) for six target parameters of the VAT area under size-biased selection, over $1{,}000$ replications. The dashed line marks the nominal level and the shaded band the range within $1.96$ Monte Carlo standard errors of it.}
\label{fig:vat_cover}
\end{figure}

However, the methods differ markedly in the validity of their confidence intervals. Figure~\ref{fig:vat_cover} displays the empirical coverage probabilities of the $95\%$ Wald confidence intervals across all six parameters. Across both sample sizes, SDRW maintains empirical coverage within Monte Carlo error of the nominal $95\%$ level in all $12$ cases, with average estimated standard errors closely matching the corresponding Monte Carlo standard deviations. By contrast, the confidence intervals of DF, SF, and Eff26 exhibit noticeable undercoverage in most settings. As shown in the last column of Table~\ref{tab:vat_sel}, SDRW also computes point estimates and standard errors for all six parameters in under two milliseconds on a single processor core, achieving valid inference at a negligible fraction of the computational cost of the competing methods.

\section{Concluding remarks}\label{discussion}
This paper proposes a model-free sieve density ratio weighting (SDRW) method for estimating target parameters defined by estimating equations under label shift without target responses. By matching covariate moments over linear sieves, SDRW estimates the marginal response density ratio via a closed-form linear least-squares projection, requiring no working models, integral equation solvers, or kernel bandwidth selection. We establish consistency and asymptotic normality for both continuous and discrete responses, prove that the continuous-response estimator attains the semiparametric efficiency bound, and provide a closed-form consistent estimator of the asymptotic variance or covariance matrix for inference.

Beyond the multi-source label shift extension developed in Section~S5 of the Supplementary Material, several directions merit further investigation. First, the framework can be extended to over-identified estimating equations by combining sieve density ratio weights with two-step generalized method of moments. Second, when the covariate dimension is large, incorporating penalized sieve selection or regularized moment matching would enable stable weight estimation without losing closed-form tractability. Finally, relaxing strict conditional invariance to allow partial or localized violations of label shift is of practical interest.

\section*{Declaration of the use of generative AI and AI-assisted technologies}
During the preparation of this work, Zichen Liu and Yuhang Han used Claude, ChatGPT and Gemini for language polishing, textual error checking, and simulation code generation. After using these AI services, all the authors reviewed and edited the generated content as necessary, and take full responsibility for the content of this publication.

\section*{Acknowledgement}
Qihua Wang's research was supported by the National Natural Science Foundation of China (General program 12271510) and a grant from the State Key Laboratory of Mathematical Sciences, Chinese Academy of Sciences. The authors thank Ruoyu Wang of Tsinghua University for suggesting the problem studied in this paper, explaining its motivation, and providing many helpful discussions.

\section*{Supplementary material}
\label{SM}
The Supplementary Material includes a review of the estimators of \citet{lee2025doubly} and \citet{lee2026efficient}, examples of estimating equations covered by our framework, the definition of H\"older smooth function classes, implementation details and additional simulation results, proofs of all theoretical results, and an extension to multi-source label shift.

\bibliographystyle{biometrika}

\bibliography{ref}

\end{document}

%% file: macros.tex
\let\top\T

\newcommand{\ba}{\bm{a}}
\newcommand{\bb}{\bm{b}}

\newcommand{\br}{\bm{r}}

\newcommand{\bx}{\bm{x}}

\newcommand{\Ab}{\mathbf{A}}
\newcommand{\Bb}{\mathbf{B}}

\newcommand{\Gb}{\mathbf{G}}

\newcommand{\Mb}{\mathbf{M}}

\newcommand{\Rb}{\mathbf{R}}

\newcommand{\Vb}{\mathbf{V}}

\newcommand{\bD}{\bm{D}}

\newcommand{\bG}{\bm{G}}

\newcommand{\bS}{\bm{S}}

\newcommand{\bU}{\bm{U}}
\newcommand{\bV}{\bm{V}}

\newcommand{\bX}{\bm{X}}

\newcommand{\bZ}{\bm{Z}}

\newcommand{\balpha}{\bm{\alpha}}
\newcommand{\bbeta}{\bm{\beta}}

\newcommand{\btheta}{\bm{\theta}}

\newcommand{\brho}{\bm{\varrho}}

\newcommand{\bphi}{\bm{\phi}}

\newcommand{\bTheta}{\bm{\Theta}}
\newcommand{\bLambda}{\bm{\Lambda}}

\newcommand{\bSigma}{\bm{\Sigma}}

\DeclareMathOperator{\Var}{{\rm Var}}


%% file: frontmatter.tex

\markboth{Z. Liu, Q. Wang and Y. Han}{Domain adaptation under label shift}

\title{Domain adaptation under label shift with unobserved target responses: a sieve density ratio weighting approach}

\author{ZICHEN LIU}
\affil{Academy of Mathematics and Systems Science, Chinese Academy of Sciences, Zhongguancun East Road, Beijing 100190, China
\email{liuzichen@amss.ac.cn}}

\author{QIHUA WANG}
\affil{Academy of Mathematics and Systems Science, Chinese Academy of Sciences, Zhongguancun East Road, Beijing 100190, China\\ School of Statistics and Data Science,  Zhejiang Gongshang University, Hangzhou 310018, 
Zhejiang, China
\email{qhwang@amss.ac.cn}}

\author{\and YUHANG HAN}
\affil{Academy of Mathematics and Systems Science, Chinese Academy of Sciences, Zhongguancun East Road, Beijing 100190, China\\ School of Mathematical Sciences, University of Chinese Academy of Sciences, Beijing 100049, China
\email{hanyuhang25@mails.ucas.ac.cn}}